\documentclass[aps,pra,twocolumn,superscriptaddress,floatfix,nofootinbib,10pt]{revtex4-2}

\usepackage{graphicx}
\usepackage{amsmath,amssymb}
\usepackage{xcolor}
\usepackage[colorlinks=true,linkcolor=blue,citecolor=blue,urlcolor=blue]{hyperref}

\newcommand{\ket}[1]{\left|#1\right\rangle}

\newcommand{\GHZ}{F_{\mathrm{GHZ}}}
\newcommand{\nt}{n_{\mathrm{t}}}
\newcommand{\Amix}{A_{\mathrm{mix}}}

\begin{document}

\title{Experimental evaluation of quantum physically unclonable functions\\
on cloud-accessible quantum processors}

%\author{Yonghoon Lee}
%\affiliation{Quantum Enhancement Inc., 3 Hoenamu-ro, Yongsan-gu, Seoul, 04343, South Korea}

\author{Moon-Seok Kim}
\affiliation{Department of Semiconductor Convergence, Chungnam National University, 99 Daehak-ro, Yuseong-gu, Daejeon 34134, Republic of Korea}

\author{Yongjin Yeom}
\affiliation{Department of Mathematics, Kookmin University, Seoul 02707, Republic of Korea}

\author{Wonmin Son}
\email{sonwm@quen.ai}
\affiliation{Quantum Enhancement Inc., 3 Hoenamu-ro, Yongsan-gu, Seoul, 04343, South Korea}

\date{\today}

\begin{abstract}
Quantum physically unclonable functions (QPUFs) offer device authentication based on quantum-mechanical rather than computational assumptions, but their security analyses assume noiseless devices. We implement the phase-estimation QPUF of Ghosh \emph{et al.}\ [Phys.\ Rev.\ Research \textbf{6}, 043306 (2024)] as a two-stage quantum phase estimation protocol and run it on cloud-accessible trapped-ion and superconducting processors, to find out whether hardware noise leaves the authentication signal intact. On the trapped-ion processor with all-to-all connectivity, the two phase-estimation outcomes remain strongly correlated: their coincidence counts cluster at the eigenphases of the secret unitary up to ten precision qubits, and the acceptance rate stays above the analytic lower bound and, for larger registers, far above the chance of a uniform guess. A genuine response is therefore distinguishable from guessing, although noise lowers the acceptance below its noiseless value. On a superconducting processor the acceptance equals the guessing level, so the protocol cannot be demonstrated there with current noise, and error mitigation recovers little. These results show that the completeness of the protocol, rather than its unforgeability, is what present hardware can test, and that the benchmarks are consistent with all-to-all connectivity and low two-qubit error being the decisive hardware features, although the devices could not be compared at equal circuit size. We also give the token-memory error that the acceptance can tolerate. Runs on a second trapped-ion processor used a circuit with a bit-order error and are excluded from these conclusions.
\end{abstract}

\maketitle

\section{Introduction}
\label{sec:intro}

Quantum processors based on superconducting circuits, trapped ions, neutral atoms and photons are now offered through cloud services. They differ widely in qubit number, connectivity, gate fidelity and supported operations. Application-level tests complement standard device metrics by showing how a structured task behaves on real hardware \cite{Preskill2018,Chen2024}.

Physically unclonable functions (PUFs) are physical systems whose uncontrollable fabrication variations act as a fingerprint, so that a device can be authenticated by challenge-response measurements \cite{Pappu2002,Gassend2002,Suh2007,Gao2020}. Quantum PUFs generalize this idea: a QPUF is an unknown, physically unclonable unitary or channel that is queried with quantum states. Formal definitions, security notions and impossibility results were given by Arapinis \emph{et al.}\ \cite{Arapinis2021}, identification protocols by Doosti \emph{et al.}\ \cite{Doosti2021}, and efficient constructions from unitary $t$-designs by Kumar \emph{et al.}\ \cite{Kumar2021}. QPUFs have also been proposed for security and trust in quantum computing \cite{Phalak2021}. Ghosh \emph{et al.}\ \cite{Ghosh2024} showed that a QPUF that is a random unitary alone cannot be existentially unforgeable, and proposed a QPUF that performs a von Neumann measurement in a Haar-random basis, which does have this property. QPE applied to a Haar-random unitary approximates such a measurement, which defines the PE-QPUF that we implement. Their analysis is for noiseless devices, and they list the cost of noise as a direction for future work. In the PE-QPUF protocol the verifier checks the consistency of two successive phase-estimation outcomes obtained from the same unknown unitary, and a tolerance $\Delta$ on their cyclic distance trades robustness against forgery security. We evaluate the robustness of the PE-QPUF by measuring the agreement between two successive phase-estimation outcomes, $m_1$ and $m_2$, within each shot. The acceptance rate at a given tolerance $\Delta$ is the fraction of shots for which the cyclic distance between the two outcomes is at most $\Delta$.
In our experiments, the secret unitary $U$ is sampled classically and compiled into native gates. Establishing device-specific uniqueness would require comparisons across independently configured QPUF instances, and establishing unforgeability would require a security analysis under a specified adversary model.

The protocol is simple in theory but demanding in practice. It requires Haar-random unitaries, controlled powers $U^{2^k}$ on many precision qubits, a measurement of the first precision register between the two QPE rounds, and enough coherence to carry a token state between two QPE rounds. We therefore pursue two goals: to test whether a QPUF can be authenticated on real devices, and to use it as a structured benchmark that exposes the practical constraints of cloud-accessible processors.

Our main results are as follows. (i) We give a hardware-oriented implementation of the two-stage PE-QPUF, including compilation of Haar-random unitaries and their controlled powers (Sec.~\ref{sec:impl}). (ii) We benchmark IonQ, IQM and Rigetti devices with GHZ, QFT and QPE circuits (Sec.~\ref{sec:bench}). (iii) We report authentication experiments on IonQ Forte-1, IonQ Forte-Enterprise-1 and Rigetti Cepheus-1-108Q, and we document a bit-order error that affects part of the data (Sec.~\ref{sec:exp}). (iv) We bound the tolerable token-memory error (Sec.~\ref{sec:theory}). (v) We assess error mitigation (Sec.~\ref{sec:em}). Overall, this work provides a real-hardware test of the robustness of the PE-QPUF protocol at the current state of the technology. The results indicate what is needed for practical applications of quantum PUFs such as processor authentication, and which of them cannot yet be addressed with the present data.

\section{Background on the QPUF}
\label{sec:bg}
Here we present the relevant background on the quantum PUF together with the quantum operations needed for its performance. Unlike the classical PUF, the quantum PUF exploits quantum states for its operations, and unclonability follows from the no-cloning theorem. A couple of essential quantum circuits are needed: phase estimation, the quantum Fourier transformation, and random unitaries.

\subsection{Quantum phase estimation}
Quantum phase estimation (QPE) is an algorithm that estimates the phase corresponding to an eigenvalue of a given unitary operator. For a unitary $U$ with eigenstate $U\ket{u}=e^{2\pi i\varphi}\ket{u}$, QPE uses $d$ precision qubits in $\ket{+}^{\otimes d}$, controlled-$U^{2^k}$ operations for $k=0,\dots,d-1$, and an inverse quantum Fourier transform (QFT), and outputs an integer $m\approx\varphi 2^d$ \cite{Kitaev1995,Cleve1998,Nielsen2000}. If the target is not an eigenstate, the outcome $m$ projects it approximately onto an eigenspace of $U$. QPE therefore acts as an approximate von Neumann measurement of $U$, which is the property that the QPUF uses \cite{Ghosh2024}. Its Kraus operators are diagonal in the eigenbasis of $U$, so repeated applications commute \cite{Ghosh2024}.

\subsection{PE-QPUF authentication}

The protocol follows Ghosh \emph{et al.}\ \cite{Ghosh2024}. The \emph{authenticator} holds the secret unitary $U$ and the \emph{verifier} checks its identity.
\begin{enumerate}
\item \emph{Token generation.} QPE with precision register $P_1$ is run on a fixed target state, and $P_1$ is measured, giving $m_1$. The target collapses to an approximate eigenstate of $U$ with phase $m_1/2^d$ and serves as the token.
\item \emph{Verification.} A second QPE with register $P_2$ acts on the token and gives $m_2$. Ideally $m_2=m_1$.
\item \emph{Decision.} The device is accepted if the cyclic distance $d_c(m_1,m_2)=\min(|m_1-m_2|,\,2^d-|m_1-m_2|)\le\Delta$.
\end{enumerate}
A larger $\Delta$ raises the acceptance probability of the legitimate device (completeness) but also the success probability of an adversary who does not hold $U$ (soundness). A uniformly random guess is accepted with probability $(2\Delta+1)/2^d$, which is one baseline for the hardware results below. The tolerance is bounded by $\Delta\le2^{d-1}$ \cite{Ghosh2024}. In the notation of Ref.~\cite{Ghosh2024} the device is a $(2^d,2^{\nt},\Delta)$-PE-QPUF, with ancilla dimension $2^d$ and unitary dimension $2^{\nt}$.

Two results of Ref.~\cite{Ghosh2024} are used below. First, for $\Delta\ge2$ the verification rate $v_R$ of an ideal device is bounded from below by
\begin{equation}
v_R\ge\bigl(1-\sqrt{1-f(\Delta)}\bigr)^2,
\label{eq:ghoshbound}
\end{equation}
with $f(\Delta)=\Bigl[1-\frac{2}{\pi^2(\sqrt\Delta+\frac12)}\Bigr]\Bigl[1-\frac{2}{\pi^2(\Delta-\frac12)}\Bigr]$. The bound does not depend on $d$, and it evaluates to 0.27 at $\Delta=2$, 0.35 at $\Delta=3$, 0.40 at $\Delta=4$ and 0.50 at $\Delta=8$. Second, the forgery probability of the ideal QPUF for an outcome not in the adversary's query set $Q_A$ is bounded by $1/(2^{\nt}-|Q_A|)$ in expectation (their Theorem~3), and the corresponding statement for the PE-QPUF (Theorem~5) holds for exponentially large dimensions, $2^d=2^{\nt}=2^{\alpha+\lambda}$ and $\Delta=2^\lambda$. Our experiments reach only $d\le15$ and $\nt\le3$, so they test the completeness of the protocol on hardware and not its unforgeability.

\subsection{Haar-random secret}
The unknownness of an ideal QPUF requires $U$ to be Haar random \cite{Ghosh2024,Arapinis2021,Kumar2021}. Exact sampling on $n$ qubits needs exponentially large circuits, whereas unitary $t$-designs give efficient approximations \cite{Dankert2009,Haferkamp2022}. For $n=1$ we sample exactly. Up to a global phase,
\begin{equation}
U=R_z(\beta)R_y(\gamma)R_z(\delta),
\label{eq:euler}
\end{equation}
with $\beta,\delta\sim\mathrm{Uniform}[0,2\pi)$ and $\cos\gamma\sim\mathrm{Uniform}[-1,1]$. For $n\ge2$ we use the QR decomposition of a complex Ginibre matrix with the phase correction of Mezzadri \cite{Mezzadri2007}. Every secret unitary is generated from a fixed seed, so that each hardware run can be reproduced exactly in a noiseless local simulation.

\section{Implementation}
\label{sec:impl}

This section describes how the QPUF is realized with quantum states and gate operations. Depending on the available resources, the required number of qubits and gate operations can be estimated. Platforms differ in qubit stability and gate fidelity, and the system fidelity determines the shape of the final signals.

\subsection{Relevant circuits and controlled powers}

The two-stage protocol can be realized within a single circuit. Stage 1 runs QPE on the precision register $P_1$ and the target $T$, and stage 2 runs a second QPE on a fresh register $P_2$ and the same target. The outcome $m_1$ is never fed forward, so the circuit contains no classically controlled operation. The pair $(m_1,m_2)$ is formed in classical post-processing from the measured outcomes of the two precision registers. The notebook code measures $P_1$ between the stages, whereas the transpiled programs submitted to IonQ have all measurements at the end of the circuit. All noiseless references in this paper are simulations of the submitted circuit, so the hardware results test this implementation of the protocol; a comparison with a sequential implementation having genuine mid-circuit measurement is not made. The token is not stored in a quantum memory between the stages, so the experiment tests the sequential protocol and circuit noise, not storage decoherence (Sec.~\ref{sec:theory} treats memory errors analytically). In a correct QPE circuit the qubit $k$ of the precision register controls $U^{2^{d-1-k}}$ and the inverse QFT includes the bit reversal of the precision register (Sec.~\ref{sec:exp}).

Applying controlled-$U$ a total of $2^k$ times is infeasible for $d\gtrsim10$. We compute $U^{2^k}$ classically by repeated squaring and compile it directly. This is possible because $U$ is known classically in our experiments. For a physical QPUF whose unitary is unknown the exponential cost of controlled powers discussed in Ref.~\cite{Ghosh2024} applies. For one target qubit, $U^{2^k}$ is a $2\times2$ unitary whose Euler angles give a controlled gate made of three controlled rotations, independent of $k$, so the gate count is linear in $d$. For several target qubits the matrix is passed to a generic unitary gate and decomposed with a quantum Shannon or KAK-type decomposition \cite{Khaneja2001,Shende2006}; this lowers the gate count but the compilation time grows rapidly with the number of target qubits.

For $d\approx30$ repeated squaring accumulates errors of order $2^k\epsilon_{\mathrm{machine}}\approx10^{-7}$ (with $\epsilon_{\mathrm{machine}}\approx10^{-16}$), which exceeds the unitarity tolerance of $10^{-8}$. We re-project each power onto the unitary group through the singular value decomposition $U=W\Sigma V^\dagger\mapsto WV^\dagger$. All singular values of a unitary equal one, so the projection is exact in infinite precision and removes the drift.

\subsection{Native gates and workflow}

Circuits are transpiled to $\{R_z,R_x,R_{xx},\text{measure}\}$ before submission to IonQ, which compiles to GPI, GPI2 and M{\o}lmer--S{\o}rensen gates \cite{Sorensen1999} with no significant change of the gate count. On IQM and Rigetti devices the compiler inserts SWAP gates for non-adjacent qubits. A submission script returns a task identifier, a second script retrieves completed results and logs all metadata, and analysis notebooks compare hardware outcomes with the local simulation.

\section{Hardware benchmarking}
\label{sec:bench}

The quantum hardware is accessed through cloud-connected QPUs of the AWS Braket service. The physical characterization of the devices is summarized below, and the generation of a GHZ state serves as a preliminary benchmark.

\subsection{Devices in Braket}

Table~\ref{tab:devices} lists the devices considered. Prices and availability are those at the time of the experiments (April to November 2026) and change frequently \cite{Braket}. IonQ Forte has a median two-qubit fidelity of about 99.6\% (0.4\% error) and a state-preparation and measurement error of about 0.5\%, with built-in debiasing and sharpening (minimum 2500 shots per mitigated task). IQM Garnet has median fidelities of 99.92\% (one qubit) and 99.51\% (two qubits). Rigetti Cepheus-1-108Q is a modular array of twelve 9-qubit chiplets with a median two-qubit fidelity of 99.1\%. IonQ Aria-1/2 and Rigetti Ankaa-3 were retired during the study; Ankaa-3 appears only in the GHZ and QFT results obtained before its retirement (Table~\ref{tab:ghz}) and is otherwise excluded from the comparison.

\begin{table*}
\caption{Devices on Amazon Braket considered in this study. Every task carries a fixed fee of 0.30~USD. MCM denotes mid-circuit measurement. For IonQ, MCM is listed on the provider's device pages but the capabilities reported through Braket for Forte contain no MCM flag. QuEra Aquila supports only analog Hamiltonian simulation and cannot run the circuits used here.}
\label{tab:devices}
\begin{ruledtabular}
\begin{tabular}{lllcccc}
Provider & Device & Technology & Qubits & Connectivity & MCM & Shot price (USD)\\
\hline
IonQ & Forte-1, Forte-Enterprise-1 & Trapped $^{171}$Yb$^+$ & 36 & All-to-all & Listed (no reset) & 0.08\\
AQT & IBEX-Q1 & Trapped $^{40}$Ca$^+$ & 12 & All-to-all & Not documented & 0.0235\\
IQM & Garnet & Superconducting & 20 & Square lattice & Experimental & 0.00145\\
IQM & Emerald & Superconducting & 54 & Square lattice & Experimental & 0.0016\\
Rigetti & Cepheus-1-108Q & Superconducting & 108 & Square lattice & Not documented & Not listed\\
QuEra & Aquila & Neutral atoms (analog) & $\le256$ & Configurable & n/a & 0.01\\
\end{tabular}
\end{ruledtabular}
\end{table*}

\subsection{Benchmark circuits}

\emph{GHZ state.} An $n$-qubit GHZ state \cite{GHZ1989} needs one Hadamard and $n-1$ CNOT gates. The metric is the ideal fraction
\begin{equation}
\GHZ=P(0\cdots0)+P(1\cdots1),
\end{equation}
which is 1 for a noiseless device and approaches $2/2^n$ for a fully depolarized one.

\emph{QFT.} The QFT applied to $\ket{0}^{\otimes n}$ should give a uniform distribution. We quantify the deviation by the total variation distance $\mathrm{TVD}=\tfrac12\sum_k|P_{\mathrm{obs}}(k)-2^{-n}|$. For $N$ shots its noiseless value is not zero, and for $N\ll2^n$ it approaches $1-N/2^n$, so large $n$ with few shots gives $\mathrm{TVD}\approx1$ regardless of device quality. The simulator with 1024 shots gives $\mathrm{TVD}\approx0.13$ at $n=6$ as a finite-sampling reference.

\emph{QPE of the $T$ gate.} Here $n$ is the total number of qubits, so the counting register has $n-1$ qubits. For $T=\mathrm{diag}(1,e^{i\pi/4})$ acting on $\ket{1}$, $\varphi=1/8$, so the ideal outcome is $m^*=2^{n-1}/8$ and the metric is $A_{\mathrm{peak}}=P(m^*)$.

\subsection{GHZ hardware results}

\begin{figure}
\includegraphics[width=\columnwidth]{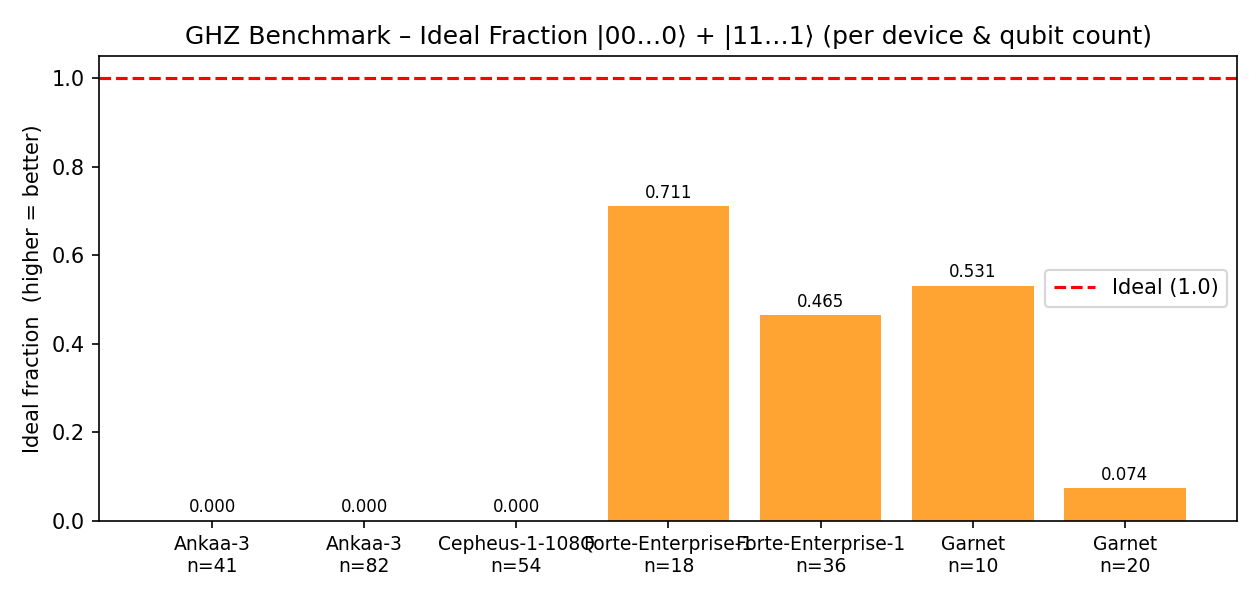}
\caption{GHZ ideal fraction $\GHZ$ for each device and qubit count. The dashed line marks the ideal value 1.}
\label{fig:ghz}
\end{figure}

Table~\ref{tab:ghz} and Fig.~\ref{fig:ghz} show the GHZ results. The simulator gives $\GHZ\approx1$ at $n=6$. IonQ Forte-Enterprise-1 keeps substantial GHZ fidelity up to its full 36 qubits, consistent with all-to-all connectivity and low two-qubit error. IQM Garnet drops from 0.531 at $n=10$ to 0.074 at $n=20$, which we attribute to SWAP routing on the square lattice. For both Rigetti devices the output is flat over all bitstrings. The GHZ ideal fraction provides a benchmark for selecting a platform for circuits that require multi-qubit operations. These results support the choice of the Forte family for the PE-QPUF experiments of Sec.~\ref{sec:exp}, where we quantify robustness by the acceptance rate computed from the paired QPE outcomes $(m_1,m_2)$.

\begin{table}
\caption{GHZ ideal fraction $\GHZ$. A value of 0.000 means that no shot returned either ideal bitstring.}
\label{tab:ghz}
\begin{ruledtabular}
\begin{tabular}{lcc}
Device & $n$ & $\GHZ$\\
\hline
IonQ Forte-Enterprise-1 & 18 & 0.711\\
IonQ Forte-Enterprise-1 & 36 & 0.465\\
IQM Garnet & 10 & 0.531\\
IQM Garnet & 20 & 0.074\\
Rigetti Ankaa-3 & 41, 82 & 0.000\\
Rigetti Cepheus-1-108Q & 54 & 0.000\\
\end{tabular}
\end{ruledtabular}
\end{table}

On IQM Garnet the QFT gives $\mathrm{TVD}=0.787$ at $n=10$ and 1.000 at $n=20$. At $n=20$ the histogram is flat at about $1/256$ per observed bitstring because only 256 shots are spread over $2^{20}$ outcomes, so $\mathrm{TVD}=1$ reflects undersampling and shows that the output is noise dominated; it does not mean that all shots fell on one bitstring. For QPE the noiseless simulator gives $A_{\mathrm{peak}}=1$ at five counting qubits (ideal bin 4). On hardware the peak accuracy is 0.012 on IQM Garnet and 0.004 on IQM Emerald at $n=10$, and 0.000 on Garnet at $n=20$, on Emerald at $n=27$ and on Forte-Enterprise-1 at $n=18$ and $36$. At $n=10$ on Garnet the most probable outcome is $m=0$, with probability about 0.09, and not the ideal bin $m^*=64$. The $T$-gate QPE benchmark therefore shows a loss of the correct bin on every device beyond about ten qubits and does not discriminate between platforms at these sizes, whereas the GHZ benchmark does.

\emph{Role of the two-qubit gate count.} A crude estimate shows why trapped-ion devices are favoured for deep circuits. A transpiled circuit with $N$ two-qubit gates of fidelity $f$ has fidelity of order $f^N$. Routing a gate between non-adjacent qubits costs SWAP gates of three CNOTs each, and the overhead is quoted as a factor 3 to 10 for arbitrary-unitary circuits on square lattices. With $f=0.99$ and $N\approx500$, $f^N\approx0.0066$. For IonQ Forte with a two-qubit infidelity of 0.75\%, $f^N\approx1/e$ after about 133 gates, so a few hundred two-qubit gates are the effective limit. The estimate uses the more conservative infidelity of 0.75\% quoted by the Braket staff; at the specified 0.4\% the same point lies near 250 gates. This agrees with the guidance from the Braket technical staff that a 20\,000-gate circuit is unlikely to give meaningful results.

\subsection{Platform constraints}

Several service limits restrict which circuits can run, independently of hardware quality.
\begin{itemize}
\item \emph{Gate and shot limits.} On-demand IonQ tasks are limited to $10^6$ as the product of gate number and shot number. This permitted 500 shots up to six precision qubits and 400 shots at seven; above this the shot number was lowered by 100 per additional precision qubit (100 shots at $d=10$). Braket Direct lifts this limit but enforces a maximum of 5000 shots per task on IonQ devices.
\item \emph{Circuit size.} Task creation fails above 20\,000 gates. A 54-qubit QPE on Cepheus-1-108Q has 43\,622 gates and the 54-qubit QFT has 44\,688, so neither could run. Outside IQM Garnet we could not run the QFT on even half of a device's qubits.
\item \emph{Qubit count.} A request for all 108 qubits of Cepheus-1-108Q was rejected because 107 were reported available, and a 108-qubit GHZ task failed without an error message. Device properties should be queried before submission.
\item \emph{Connectivity.} On Garnet with one target qubit, the nominal limit of nine precision qubits could not be reached because buffer qubits are needed for SWAP routing.
\item \emph{Mid-circuit measurement and reset.} IonQ lists such a capability, but the capabilities reported through Braket for Forte contain no MCM flag, and qubit reset is not available through Braket on any IonQ device, including Forte-Enterprise-1, which prevents qubit reuse.
\end{itemize}

\section{QPUF experiments}
\label{sec:exp}

The QPUF is simulated on the quantum devices available through Braket. The number of qubits and the number of shots were chosen from the estimated run time and the accumulation of errors. The results reflect the imperfections of the tested devices, although these are among the best services currently available.

\subsection{Data sets and circuit versions}

The experiments comprise 292 task entries (Appendix~\ref{app:summary}). Two circuit versions must be distinguished. The IonQ Forte-1 runs of April 2026 and the Rigetti runs of August 2026 used the correct QPE circuit. All IonQ Forte-Enterprise-1 runs of 1 June 2026 (Braket Direct) and of 12 to 16 June 2026 (debiasing and noise-mitigation runs) applied the inverse QFT to the precision register without the bit reversal. We call this the bit-order-error circuit. It smears the phase estimate across bins even in a noiseless simulation, so the Forte-Enterprise-1 data must be compared with a noiseless simulation of the circuit that was submitted and not with the ideal QPE. The hardware outcomes match the noiseless simulation of the bit-order-error circuit (total variation distance 0.09 to 0.11 for $d=2,4,6$ and 0.21 to 0.27 for $d=10$, the latter limited by shot noise) but match the correct circuit only at distances of 0.40 to 0.99. For $d=4$, $\nt=1$ the noiseless acceptance at $\Delta\le2$ is 0.46 for the bit-order-error circuit against about 0.89 for the correct circuit with the same unitary and seed. These runs therefore show that the hardware tracks the smeared distribution; they are not evidence for a working PUF response under the correct protocol. The only Forte-Enterprise-1 hardware run of the correct circuit is a gate-limit probe ($d=3$, $\nt=3$, 100 shots).

\subsection{One target qubit on IonQ Forte-1 (correct circuit)}

With one target qubit the secret is compiled with three controlled rotations per precision qubit. We ran $d=2$ to $10$ with Haar seed 100, using 500 shots for $d\le6$, 400 at $d=7$, 300 at $d=8$, 200 at $d=9$ and 100 at $d=10$ (the $d=10$ run of Fig.~\ref{fig:map2}); a 200-shot run at $d=10$ also succeeded. Two further seeds (42 and 33) were run at $d=7$ with 400 shots. Each hardware run is paired with a noiseless simulation of the same unitary regenerated from the logged seed.

\begin{figure*}
\includegraphics[width=0.9\textwidth]{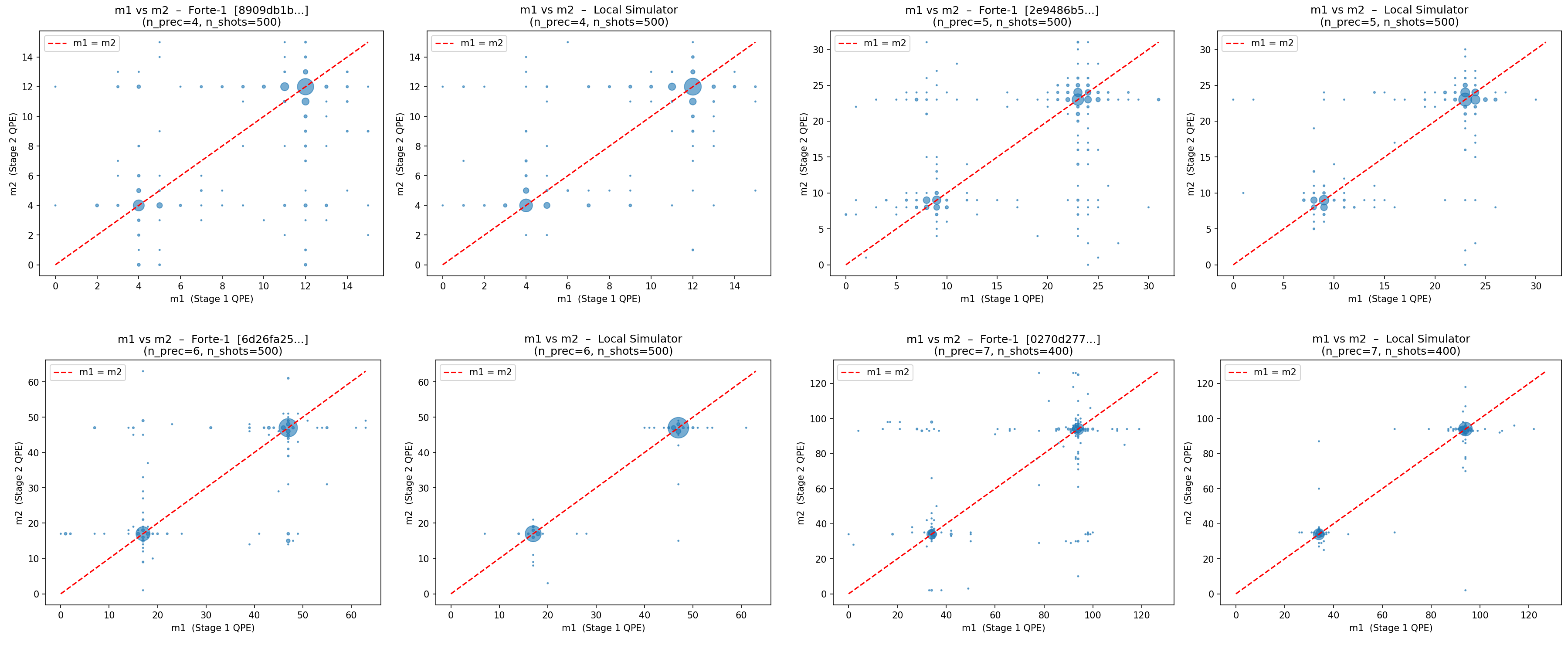}
\caption{Coincidence maps ($m_1$ against $m_2$) of the two-stage QPUF on IonQ Forte-1 (left panel of each pair) and the noiseless simulator (right panel) for $d=4,5,6$ and $7$ precision qubits (500, 500, 500 and 400 shots). Circle area is proportional to the number of shots and the dashed line is $m_1=m_2$.}
\label{fig:map1}
\end{figure*}

\begin{figure*}
\includegraphics[width=0.9\textwidth]{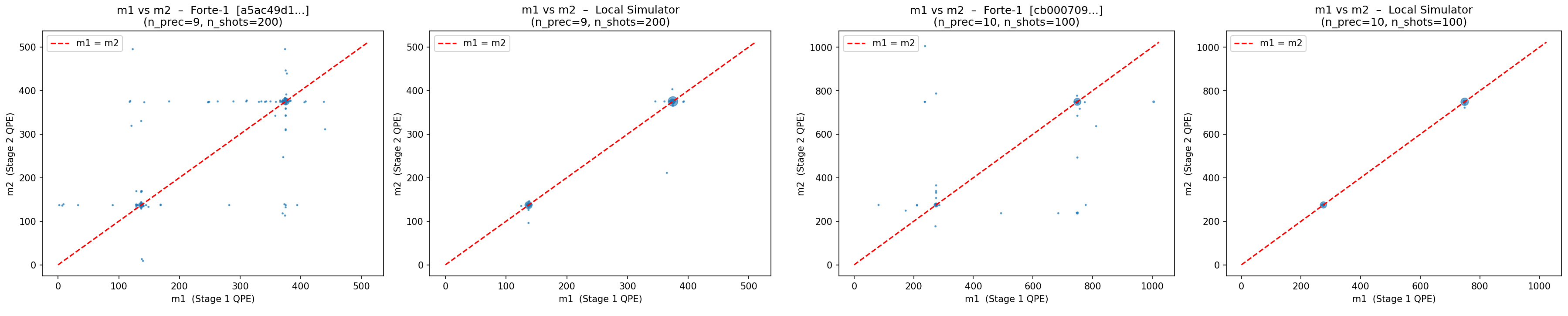}
\caption{As Fig.~\ref{fig:map1}, for $d=9$ (200 shots) and $d=10$ (100 shots).}
\label{fig:map2}
\end{figure*}

The raw output is a list of pairs $(m_1,m_2)$, where $m_1$ is read from the first precision register and $m_2$ from the second. Figures~\ref{fig:map1} and \ref{fig:map2} show the number of shots at each pair as the area of a circle. For a noiseless device and an exact eigenstate token, all shots lie on the diagonal $m_1=m_2$. A count on the diagonal at an eigenphase position is a \emph{coincidence}: the second QPE reproduced the integer of the first. A count on a horizontal or vertical line through a cluster means that one readout moved while the other stayed.

\paragraph*{Two coincidence clusters at $\pm\varphi$.} Every map has two clusters, at $(m_+,m_+)$ and $(m_-,m_-)$, which sharpen with increasing $d$. Their positions, read from Figs.~\ref{fig:map1} and \ref{fig:map2}, scale with $2^d$ and satisfy $m_++m_-=2^d$ (Table~\ref{tab:peaks}). This is expected, since the Euler form of Eq.~\eqref{eq:euler} omits the global phase, so $U\in\mathrm{SU}(2)$ has eigenvalues $e^{\pm2\pi i\varphi}$. In the sequential protocol the first QPE projects the target onto one of the two eigenstates, and the second QPE should return the same integer. In the submitted circuit the quantity measured is the correlation between $m_1$ and $m_2$, and the concentration of counts near the diagonal shows that the second QPE often reproduces the first phase estimate. Each cluster collects about half of the counts.

\begin{table}
\caption{Cluster positions read from the hardware coincidence maps (Haar seed 100). They agree with the simulator in every case.}
\label{tab:peaks}
\begin{ruledtabular}
\begin{tabular}{ccccc}
$d$ & $(m_+,m_-)$ & $m_++m_-$ & \multicolumn{2}{c}{$m/2^d$}\\
\hline
4 & 4, 12 & 16 & 0.25 & 0.75\\
5 & 9, 23 & 32 & 0.28 & 0.72\\
6 & 17, 47 & 64 & 0.27 & 0.73\\
7 & 34, 94 & 128 & 0.27 & 0.73\\
10 & $\approx$275, $\approx$750 & $\approx$1025 & $\approx$0.27 & $\approx$0.73\\
\end{tabular}
\end{ruledtabular}
\end{table}

\begin{figure*}
\includegraphics[width=0.9\textwidth]{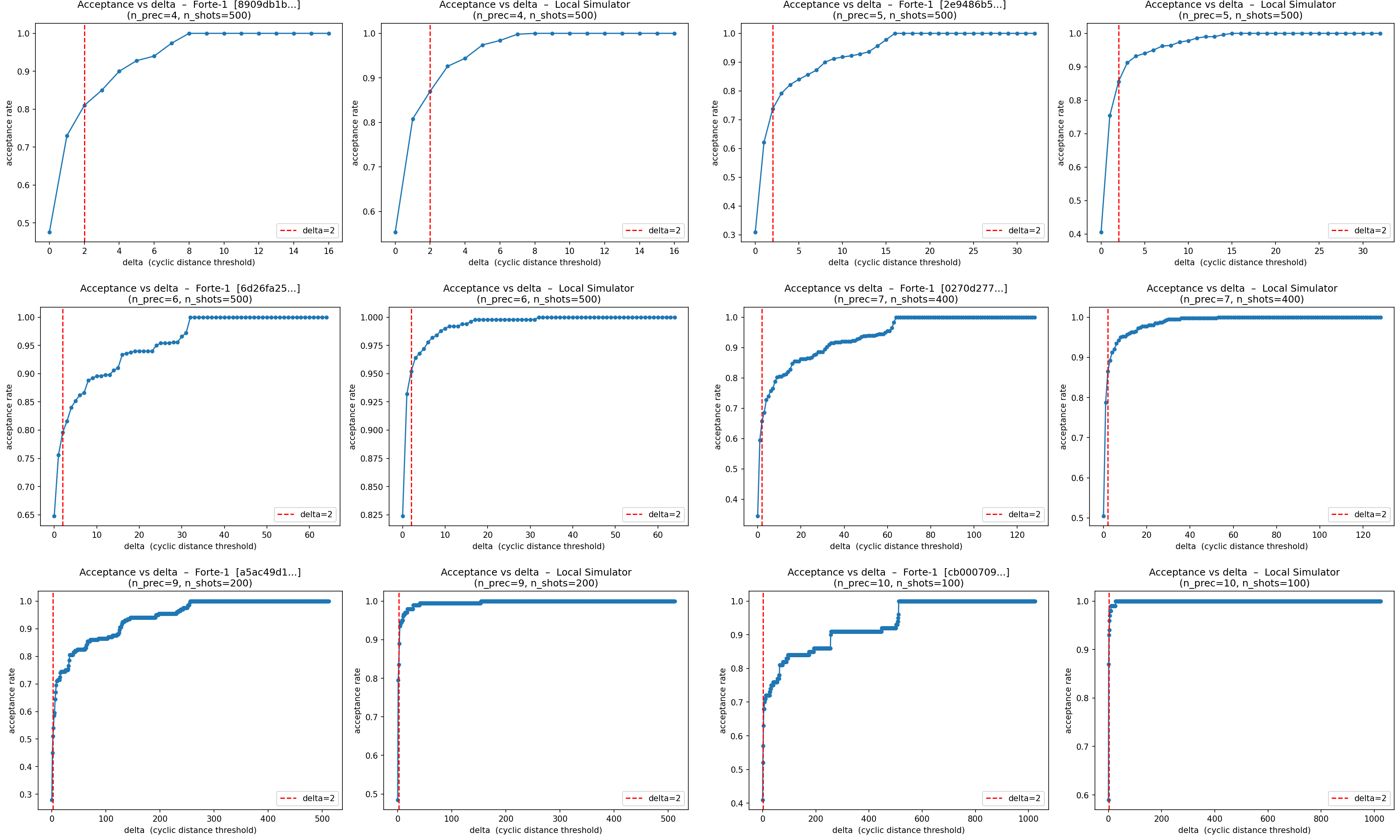}
\caption{Acceptance rate against $\Delta$ for $d=4,5$ (top), $6,7$ (middle) and $9,10$ (bottom). Each pair shows the hardware (left) and the noiseless simulator (right). The dashed line marks $\Delta=2$.}
\label{fig:acc}
\end{figure*}

\begin{figure*}
\includegraphics[width=0.9\textwidth]{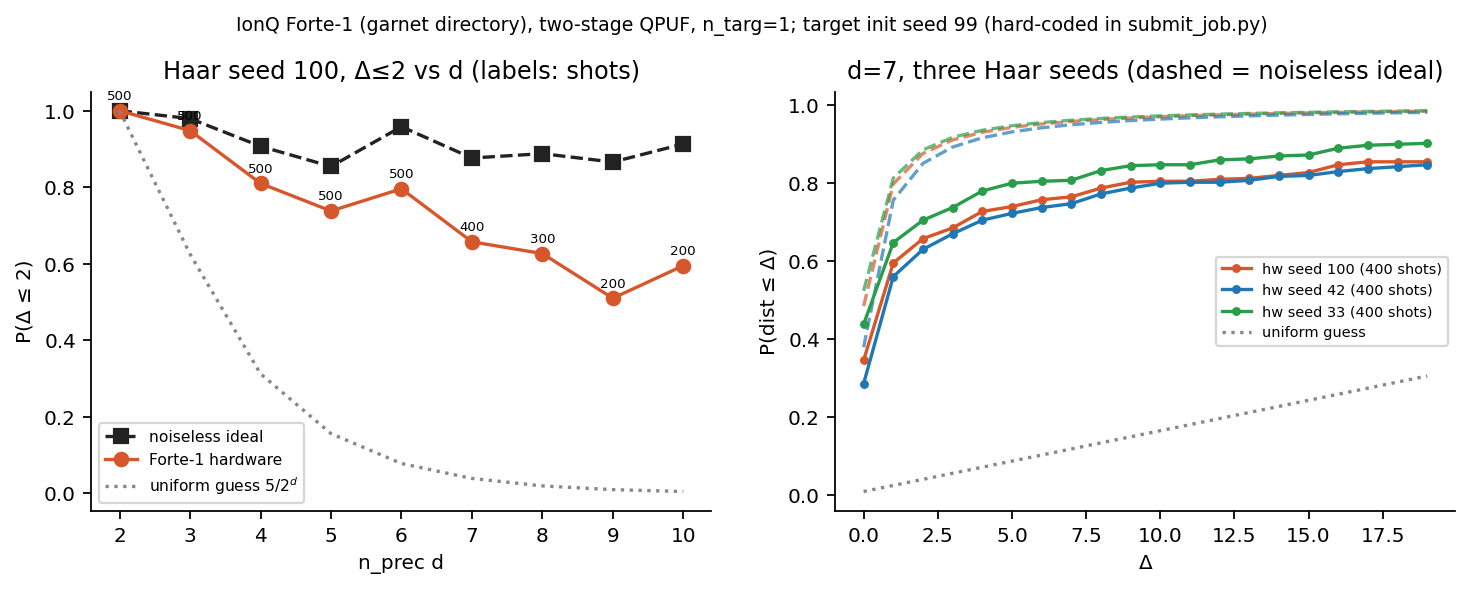}
\caption{IonQ Forte-1 (April 2026, correct circuit), two-stage QPUF with $\nt=1$ and $d=2$ to $10$ (200 to 500 shots; the labels give the shots). Left: $P(\Delta\le2)$ for hardware, the closed-form noiseless ideal and the uniform guess against $d$ (Haar seed 100). Right: acceptance curves at $d=7$ for three Haar seeds (hardware, solid; noiseless ideal, dashed).}
\label{fig:ideal}
\end{figure*}

\paragraph*{Acceptance rate.} The acceptance rate at tolerance $\Delta$ is the fraction of shots with $d_c(m_1,m_2)\le\Delta$, i.e.\ the cumulative coincidence count along the diagonal. The tolerance $\Delta$ is specified in phase bins. With $d$ precision qubits, the maximum allowed cyclic phase difference between the two QPE estimates is $2\pi\Delta/2^d$ radians. Thus $\Delta=2$ corresponds to $45^\circ$ at $d=4$, $5.625^\circ$ at $d=7$, and approximately $0.703^\circ$ at $d=10$. We use $\Delta=2$ as a common two-bin threshold for comparing acceptance rates across the tested values of $d$, which is also the smallest value for which the bound of Eq.~\eqref{eq:ghoshbound} applies. For a specific application, $\Delta$ should be chosen to meet the required acceptance rate for the legitimate device and the false-acceptance criterion under the relevant threat model. Table~\ref{tab:acc} gives the values at $\Delta=2$ and Fig.~\ref{fig:acc} the full curves, and Fig.~\ref{fig:ideal} compares the hardware with the closed-form noiseless acceptance for all $d$.

\begin{table*}
\caption{Acceptance rate at $\Delta=2$ on IonQ Forte-1 (Haar seed 100, correct circuit) compared with the closed-form noiseless value and the uniform guess $(2\Delta+1)/2^d$. The analytic lower bound of Eq.~\eqref{eq:ghoshbound} is 0.27 for all $d$. The ratio is hardware over uniform guess. The $d=10$ row is the 200-shot run; Figs.~\ref{fig:map2} and \ref{fig:acc} show the 100-shot run.}
\label{tab:acc}
\begin{ruledtabular}
\begin{tabular}{ccccccc}
$d$ & Shots & Hardware & Noiseless ideal & Deficit & Uniform guess & Ratio\\
\hline
4 & 500 & 0.810 & 0.907 & 0.097 & 0.3125 & 2.6\\
7 & 400 & 0.657 & 0.876 & 0.219 & 0.0391 & 17\\
10 & 200 & 0.595 & 0.913 & 0.318 & 0.0049 & 122\\
\end{tabular}
\end{ruledtabular}
\end{table*}

Four observations follow from the coincidence counts.
(i)~The noiseless acceptance is below 1 at small $\Delta$. QPE with finite $d$ is an approximate measurement: the eigenphase is not an integer multiple of $2^{-d}$ and sidelobes spread the counts. For $d=7$ the noiseless value at $\Delta=0$ is 0.38 to 0.52 for the three seeds (Table~\ref{tab:seeds}). This is the intrinsic completeness error of the protocol, so the hardware noise is the gap to the noiseless value and not the distance to 1.
(ii)~The gap grows with $d$. At $\Delta=2$ the deficit is 0.10 at $d=4$, 0.22 at $d=7$ and 0.32 at $d=10$, with one-standard-deviation statistical errors of about 0.02, 0.02 and 0.04 for 500, 400 and 200 shots. The growth follows the gate count, which rises with $d$ through the controlled rotations and the $O(d^2)$ inverse QFT. Table~\ref{tab:acc} uses the 200-shot run at $d=10$, whereas Figs.~\ref{fig:map2} and \ref{fig:acc} show the 100-shot run, which gives a hardware value near 0.68. The two values differ by 0.085, about 1.4 times their combined statistical error of 0.06.
(iii)~The hardware acceptance stays above the analytic lower bound of 0.27 at all $d$, and far above the uniform guess for $d\ge7$ (Table~\ref{tab:acc}). A uniform guess is a weak adversary, since an attacker who knew the two cluster positions would do better, and the single-target token has only $2^{\nt}=2$ eigenstates (Sec.~\ref{sec:theory}), so these numbers are not a security statement.
(iv)~The seed dependence at $d=7$ is moderate (Table~\ref{tab:seeds}): the hardware value at $\Delta=0$ lies at 71\%, 75\% and 84\% of the noiseless value for the three seeds. No repeat run of the same configuration exists, so run-to-run spread is not measured.

\begin{table}
\caption{Acceptance at $\Delta=0$ for $d=7$ (400 shots) and three Haar seeds on IonQ Forte-1.}
\label{tab:seeds}
\begin{ruledtabular}
\begin{tabular}{ccc}
Seed & Hardware & Noiseless ideal\\
\hline
100 & 0.345 & 0.485\\
42 & 0.285 & 0.378\\
33 & 0.438 & 0.523\\
\end{tabular}
\end{ruledtabular}
\end{table}

At large $\Delta$ the $d=10$ hardware curve climbs in steps, reaching 0.91 at $\Delta\approx250$ and 1 only at $\Delta=2^{d-1}=512$. These tail counts come from shots in which one readout fell on the wrong cluster or on a random integer, and no practical $\Delta$ should accept them. A comparison with the simulation of Ghosh \emph{et al.}\ \cite{Ghosh2024}, who report verification rates of about 0.9 at $\Delta=2$ for noiseless devices (their simulation uses $\nt=3$ target qubits), shows that our noiseless values (0.88 to 0.91) are of the same size.

\subsection{IonQ Forte-Enterprise-1 (bit-order-error circuit)}

\begin{figure*}
\includegraphics[width=0.7\textwidth]{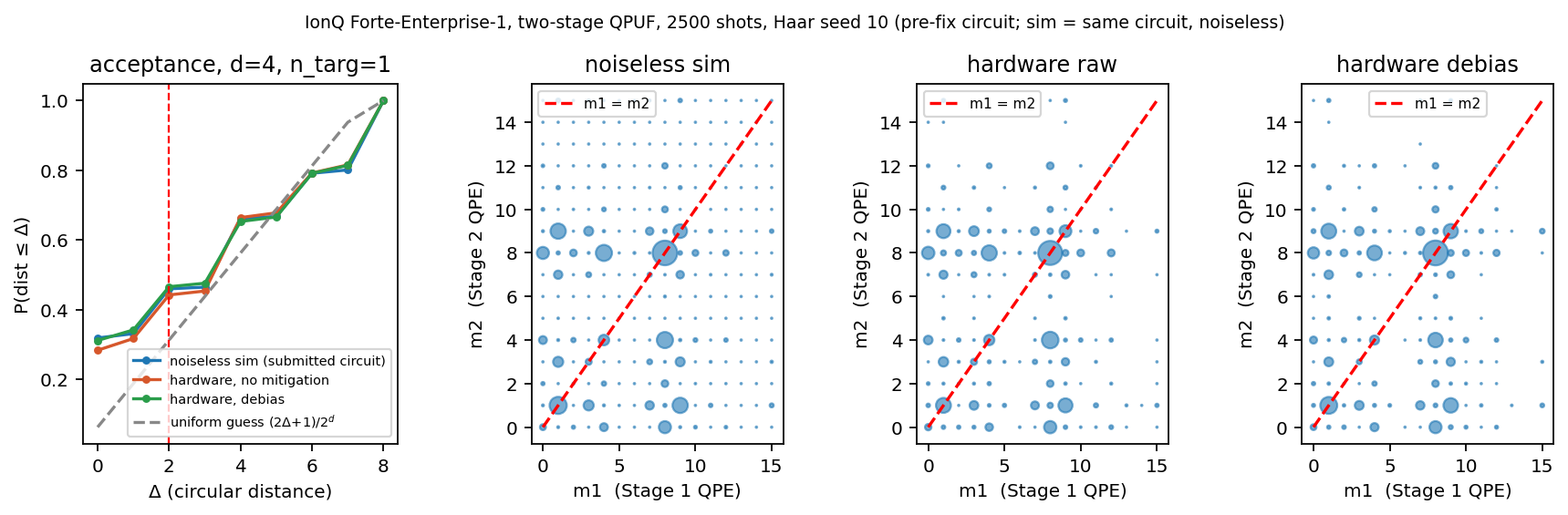}\\[2pt]
\includegraphics[width=0.7\textwidth]{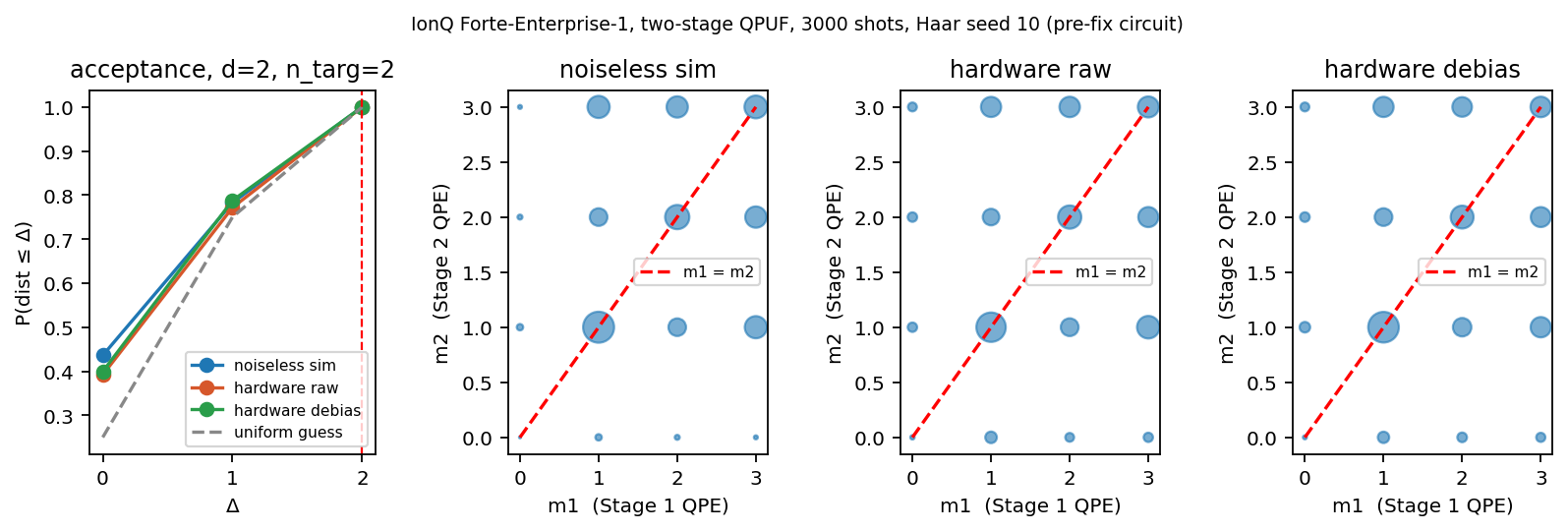}\\[2pt]
\includegraphics[width=0.7\textwidth]{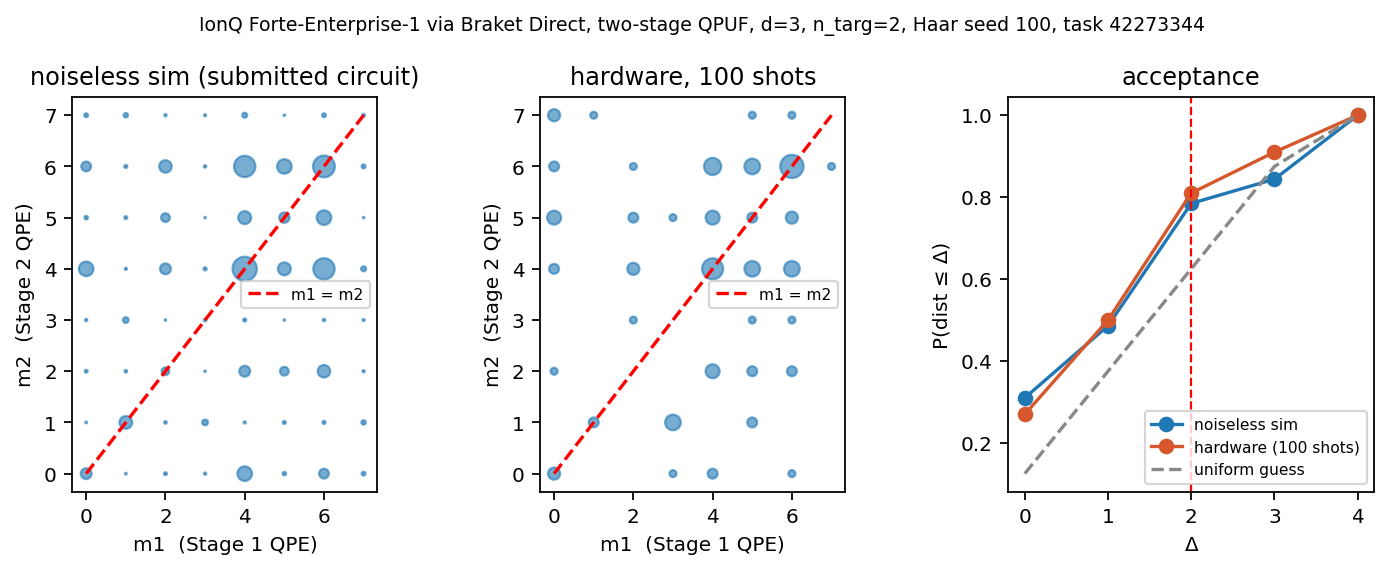}
\caption{IonQ Forte-Enterprise-1, two-stage QPUF with the bit-order-error circuit. Top: $d=4$, $\nt=1$, 2500 shots, noiseless simulation of the submitted circuit, raw hardware and IonQ debias, with acceptance curves and the uniform-guess line. Middle: $d=2$, $\nt=2$, 3000 shots. Bottom: Braket Direct reservation, $d=3$, $\nt=2$, 100 shots.}
\label{fig:debias}
\end{figure*}

\begin{figure*}
\includegraphics[width=0.5\textwidth]{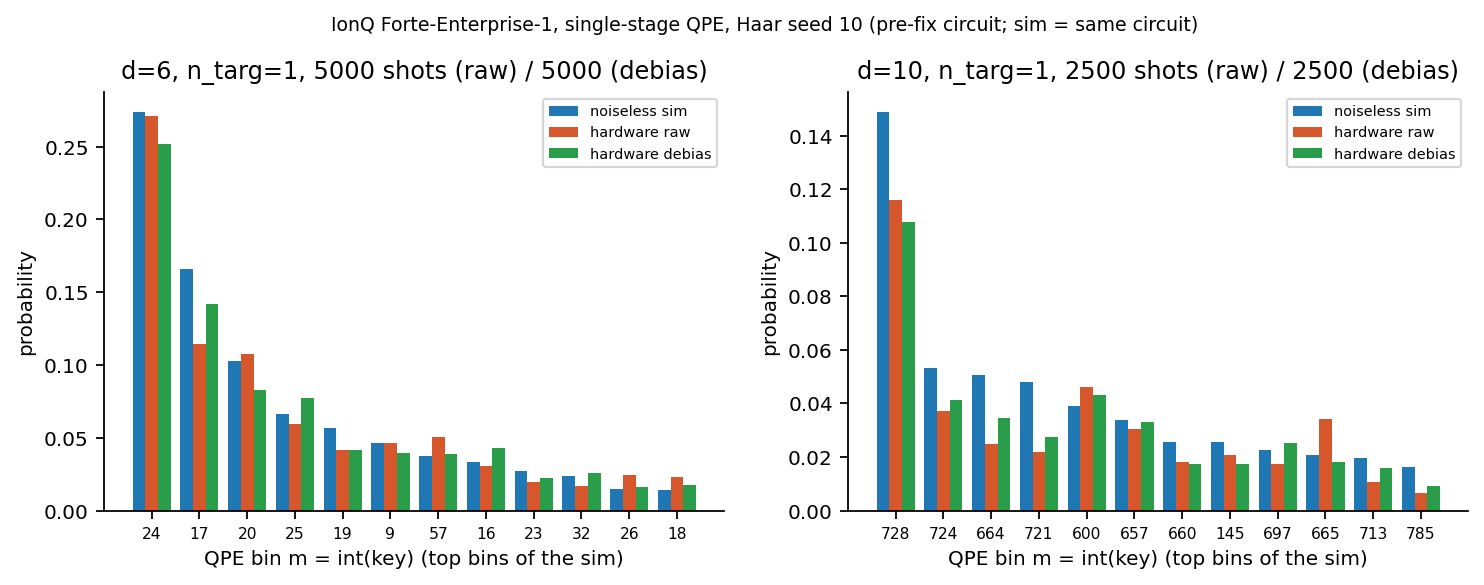}\hfill
\includegraphics[width=0.4\textwidth]{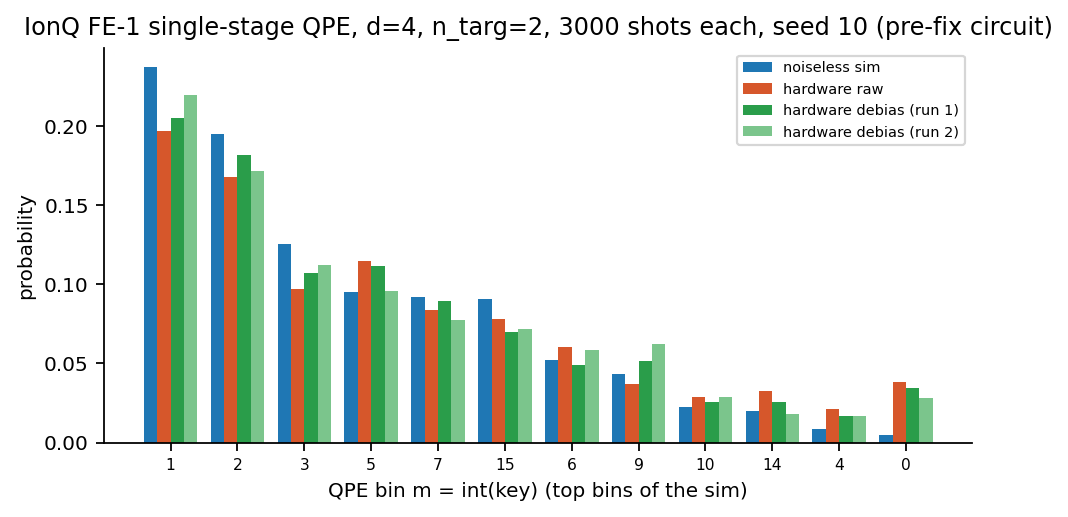}
\caption{IonQ Forte-Enterprise-1, single-stage QPE with a Haar-random unitary and the bit-order-error circuit. Left: $\nt=1$, $d=6$ (5000 shots) and $d=10$ (2500 shots), top 12 bins of the simulation against raw hardware and IonQ debias. Right: $\nt=2$, $d=4$, 3000 shots, with two independent debias runs.}
\label{fig:single}
\end{figure*}

Table~\ref{tab:fe} summarises the Forte-Enterprise-1 runs. The on-demand runs compare raw hardware, IonQ debiasing and the noiseless simulation of the submitted circuit. For $d=4$, $\nt=1$ (2500 shots) the acceptance at $\Delta\le2$ is 0.442 (raw), 0.466 (debias) and 0.460 (simulation), and at $\Delta=0$ it is 0.283, 0.311 and 0.318 (Fig.~\ref{fig:debias}). For $d=2$, $\nt=2$ (3000 shots) the acceptance at $\Delta=0$ is 0.392 (raw), 0.399 (debias) and 0.436 (simulation); with four bins this case cannot discriminate bit-order conventions. In the single-stage QPE runs the probability on the top bin of the simulation is 0.274, 0.271 and 0.252 for simulation, raw and debias at $d=6$, 0.149, 0.116 and 0.108 at $d=10$ ($\nt=1$), and 0.237, 0.197 and 0.205 (0.220 in a second debias run) at $d=4$, $\nt=2$ (Fig.~\ref{fig:single}). Debiasing does not improve the quantities reported, and the two-stage debias runs have no replicates.

\begin{table*}
\caption{IonQ Forte-Enterprise-1 two-stage runs with the bit-order-error circuit (1 and 16 June 2026). Hardware, IonQ debias and noiseless simulation of the submitted circuit are given as raw/debias/simulation. The simulator panel is not drawn beyond 14 qubits ($2d+\nt>14$), and a dash means that the run does not exist or has no simulation.}
\label{tab:fe}
\begin{ruledtabular}
\begin{tabular}{ccccccc}
$d$ & $\nt$ & Shots & Mode & $P(\Delta=0)$ & $P(\Delta\le2)$ & Uniform guess\\
\hline
4 & 1 & 2500 & on-demand & 0.283/0.311/0.318 & 0.442/0.466/0.460 & 0.3125\\
2 & 2 & 3000 & on-demand & 0.392/0.399/0.436 & 1.000/1.000/1.000 & 1\\
3 & 2 & 100 & reservation & 0.270/--/0.310 & 0.810/--/0.785 & 0.625\\
10 & 2 & 1000 & reservation & 0.007/--/-- & 0.022/--/-- & 0.0049\\
15 & 2 & 1000 & reservation & 0.000/--/-- & 0.001/--/-- & 0.00015\\
10 & 3 & 800 & reservation & 0.001/--/-- & 0.005/--/-- & 0.0049\\
\end{tabular}
\end{ruledtabular}
\end{table*}

\begin{figure*}
\includegraphics[width=0.9\textwidth]{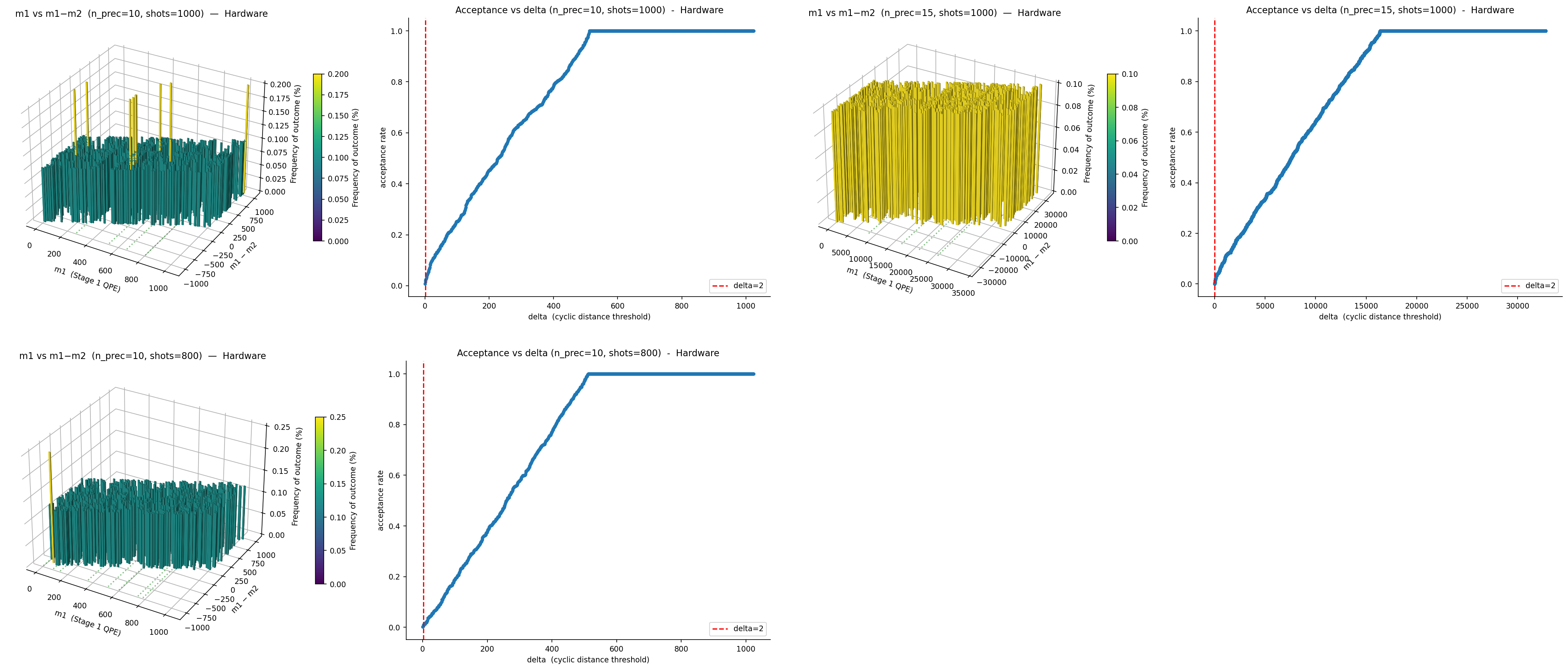}
\caption{IonQ Forte-Enterprise-1 (Braket Direct, bit-order-error circuit). Top left: $d=10$, $\nt=2$ (1000 shots). Top right: $d=15$, $\nt=2$ (1000 shots). Bottom left: $d=10$, $\nt=3$ (800 shots). In each case the left panel is the frequency of outcomes over $m_1$ and $m_1-m_2$ and the right panel the acceptance against $\Delta$; the dashed line marks $\Delta=2$.}
\label{fig:multi}
\end{figure*}

Under the Braket Direct reservation, runs with two and three target qubits and 10 to 15 precision qubits were also performed (1000 shots, and 800 shots for three targets). The $(m_1,m_2)$ pairs no longer form clusters (Fig.~\ref{fig:multi}). A working QPUF gives a ridge at $m_1-m_2=0$ that is highest at the eigenphases of the secret unitary, but for $(d,\nt)=(10,2)$, $(15,2)$ and $(10,3)$ the histogram shows no ridge at $m_1-m_2=0$. The acceptance at $\Delta=2$ is 0.022, 0.001 and 0.005, against uniform-guess values of 0.0049, $1.5\times10^{-4}$ and 0.0049, the curves are nearly straight lines that reach 1 at $\Delta\approx2^{d-1}$, and only $(10,2)$ lies clearly above the uniform guess (22 against about 5 counts expected in 1000 shots), so the output is close to, but not exactly, flat. These runs used the bit-order-error circuit, and no noiseless simulation can be drawn at these sizes. The flat output therefore cannot be attributed to the gate budget alone, and we regard these runs as inconclusive for the protocol. A gate budget of roughly $10^2$ two-qubit gates at the 0.75\% infidelity quoted for Forte would make the output indistinguishable from noise in any case. Runs at $\nt=1$ with $d=10$ and $15$ under the reservation were submitted but their results were not retrieved; Table~\ref{tab:summary} lists five unretrieved reservation entries in total. Transpiled gate counts and wall-clock times per task are not reported here.

\subsection{Rigetti Cepheus-1-108Q (correct circuit)}

\begin{figure*}
\includegraphics[width=0.9\textwidth]{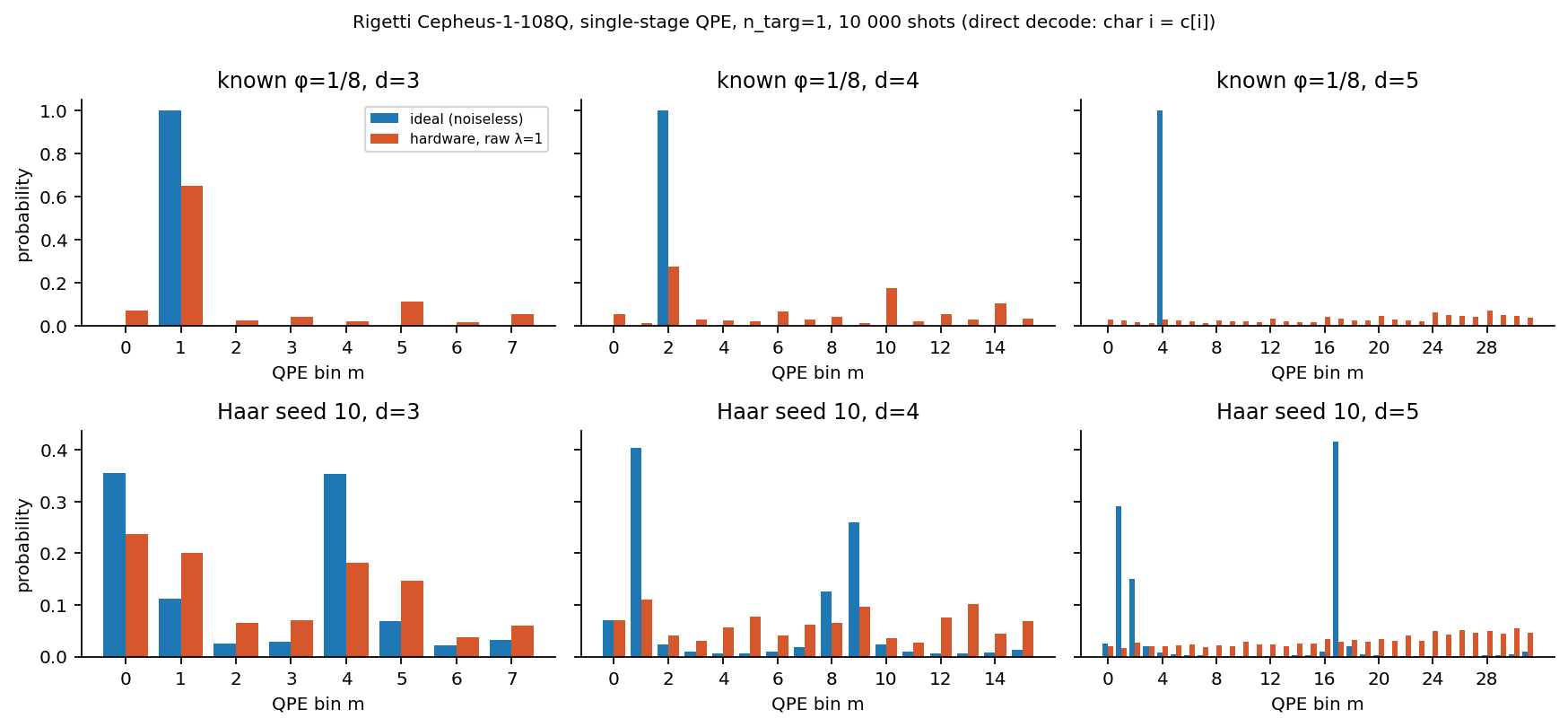}
\caption{Rigetti Cepheus-1-108Q, single-stage QPE, $\nt=1$, $d=3,4,5$, 10\,000 shots, no mitigation, 7 August 2026. Hardware histograms (raw $\lambda=1$) against the noiseless ideal for the known answer $\varphi=1/8$ (top) and for a Haar-random unitary with seed 10 (bottom).}
\label{fig:rigsingle}
\end{figure*}

A one-hour Braket Direct reservation of Rigetti Cepheus-1-108Q took place on 7 August 2026. The runs used the correct circuit and raw Braket keys with direct decoding. In the known-answer single-stage QPE runs ($\varphi=1/8$, $\nt=1$) the peak lands at bin $2^{d-3}$ for $d=3$ and $4$, as expected, but the probability of the correct bin falls rapidly with $d$: 0.651 at $d=3$, 0.277 at $d=4$ and 0.031 at $d=5$ (Fig.~\ref{fig:rigsingle}). The files for $d\ge5$ are close to the noise floor, so their bit order cannot be confirmed from their own data. For a Haar-random unitary (seed 10) the mass on the top bin of the ideal distribution is 0.237, 0.110 and 0.029 on hardware against 0.355, 0.405 and 0.417 ideally at $d=3,4,5$. The $d=5$ correct-bin probability is 0.031 in the raw run of Fig.~\ref{fig:rigsingle} but 0.052 at $\lambda=1$ in the folding batch of Fig.~\ref{fig:em}. The difference is about ten times the statistical error for 10\,000 shots and is not resolved; the $d=5$ value should be read as roughly 0.03 to 0.05.

\begin{figure}
\includegraphics[width=\columnwidth]{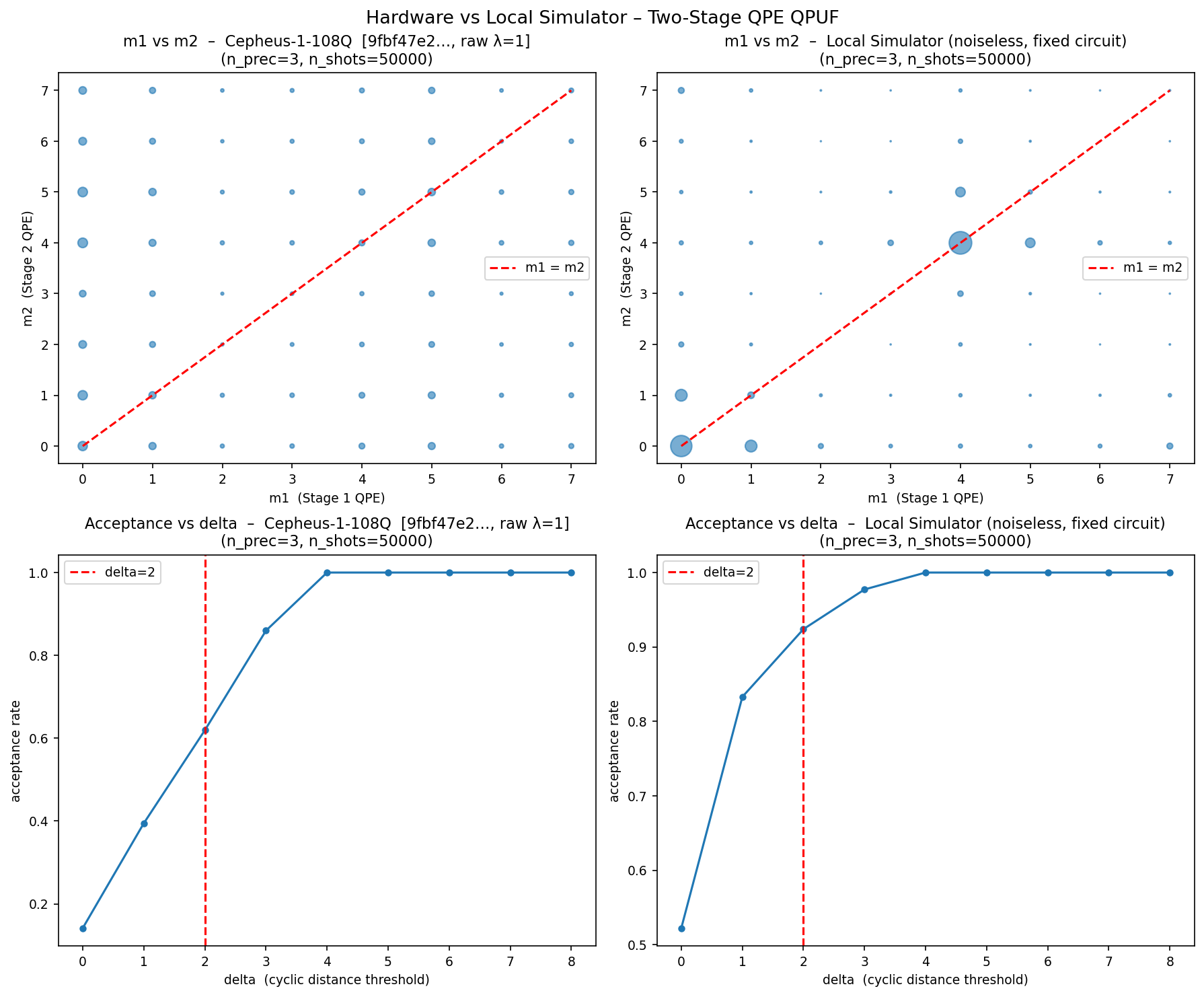}
\caption{Rigetti Cepheus-1-108Q (Braket Direct), two-stage QPUF, $\nt=1$, $d=3$, 50\,000 shots, raw $\lambda=1$. Left: hardware; right: noiseless simulation of the correct circuit. Top: $(m_1,m_2)$ maps; bottom: acceptance against $\Delta$.}
\label{fig:rig1}
\end{figure}

\begin{figure*}
\includegraphics[width=0.9\textwidth]{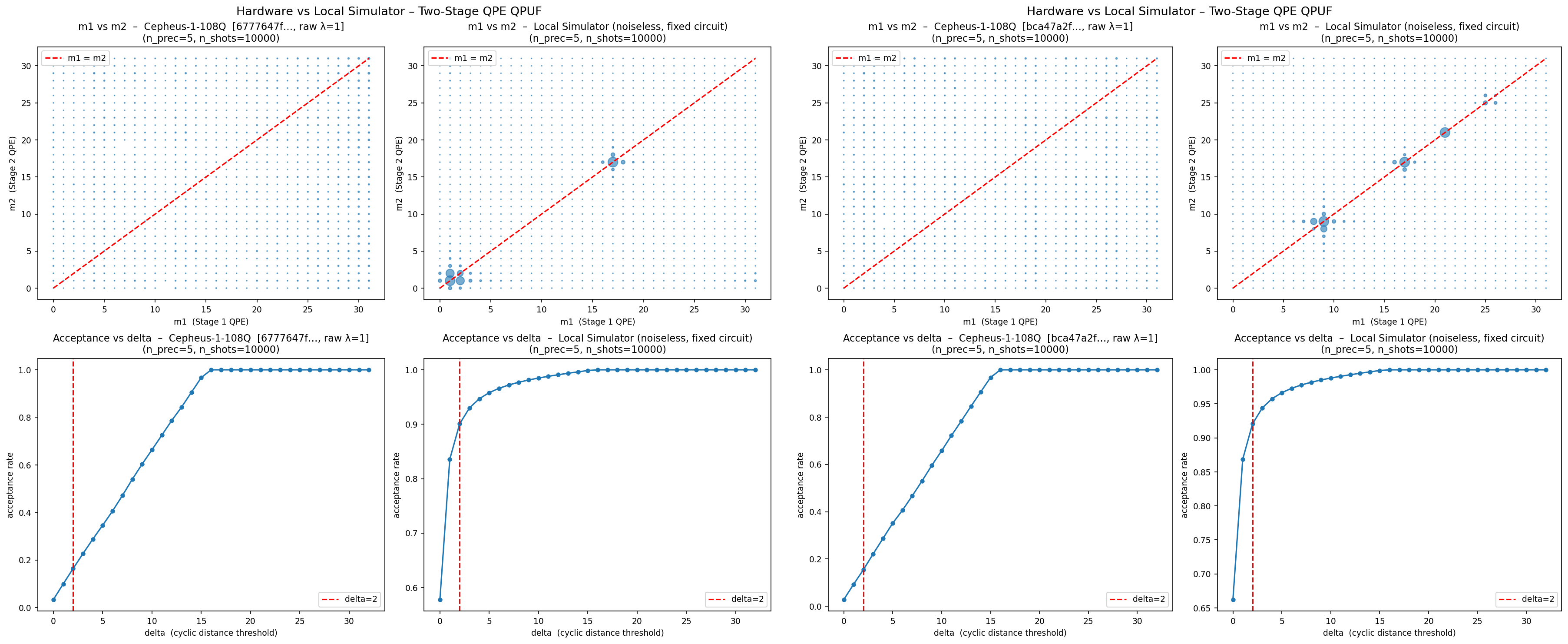}
\caption{Rigetti Cepheus-1-108Q, two-stage QPUF, $d=5$, 10\,000 shots each, raw $\lambda=1$. Left group: $\nt=1$; right group: $\nt=2$. In each group the left panels are hardware and the right panels the noiseless simulation.}
\label{fig:rig2}
\end{figure*}

Two-stage Rigetti runs exist only for $d=3$, $\nt=1$ and for $d=5$, $\nt=1$ and $2$ (there is no $d=4$ run). Table~\ref{tab:rig} and Figs.~\ref{fig:rig1} and \ref{fig:rig2} show them. For $d=3$ the hardware acceptance at $\Delta\le2$ is 0.619 against the uniform-guess value 0.625 and the noiseless value 0.924. For $d=5$ it is 0.164 ($\nt=1$) and 0.155 ($\nt=2$) against 0.156 for a uniform guess and about 0.90 and 0.92 noiseless. The Rigetti hardware is therefore at the noise floor of the protocol, and the PUF regime at larger $d$ is unknown.

\begin{table}
\caption{Rigetti Cepheus-1-108Q two-stage QPUF (Haar seed 10, raw $\lambda=1$, correct circuit). Entries are hardware/noiseless simulation.}
\label{tab:rig}
\begin{ruledtabular}
\begin{tabular}{cccccc}
$d$ & $\nt$ & Shots & $P(\Delta=0)$ & $P(\Delta\le2)$ & Guess\\
\hline
3 & 1 & 50\,000 & 0.142/0.522 & 0.619/0.924 & 0.625\\
5 & 1 & 10\,000 & 0.034/0.578 & 0.164/0.901 & 0.156\\
5 & 2 & 10\,000 & 0.028/0.662 & 0.155/0.921 & 0.156\\
\end{tabular}
\end{ruledtabular}
\end{table}

\section{Error categories and token-memory errors}
\label{sec:theory}

Errors in the two-stage PE-QPUF fall into three categories: (i) gate and circuit errors inside the two QPEs, (ii) readout errors on $P_1$ and $P_2$, and (iii) memory errors on the token $T$ between the stages. The error mitigation of Sec.~\ref{sec:em} targets categories (i) and (ii) only. In our experiments the token is not stored in a quantum memory between the stages, so category (iii) is absent from the data. A protocol with a storage delay is the more realistic scenario for a token held in a quantum memory, and the present results do not include it. On hardware the unmeasured $P_1$ sits idle during stage 2, so its idle noise counts as a category-(i) error.

For a channel $\mathcal E$ acting on $T$ between the stages, with $N=2^{\nt}$ and eigenvectors $\ket{u_k}$ of $U$, only the eigenbasis transition matrix $T_{jk}=\langle u_j|\mathcal E(|u_k\rangle\langle u_k|)|u_j\rangle$ matters, because the stage-2 POVM is diagonal in the eigenbasis. Dephasing in the eigenbasis of $U$ leaves the acceptance $A$ unchanged (numerically to $10^{-16}$), whereas computational-basis $Z$ dephasing changes it by $-0.158$, $-0.166$ and $-0.553$ for the three cases of Table~\ref{tab:thr}. For a depolarizing memory $\mathcal E_p(\rho)=(1-p)\rho+pI/N$ the acceptance is exactly linear in $p$ (verified to $2\times10^{-16}$),
\begin{equation}
A(p)=A_0-p\,(A_0-\Amix),\qquad p_{\max}=\frac{A_0-A^*}{A_0-\Amix},
\label{eq:pmax}
\end{equation}
where $A_0$ is the noiseless acceptance at $\Delta=2$, $\Amix$ is the acceptance when stage 2 is fed $I/N$ scored against the genuine $m_1$, and $A^*$ is the required genuine acceptance. For an exponential memory $p(\tau)=1-e^{-\tau/T_{\mathrm{mem}}}$ the maximum storage time is $\tau_{\max}=-T_{\mathrm{mem}}\ln(1-p_{\max})$.

\begin{table}
\caption{Memory threshold for $A^*=0.8$ (simulation only; Haar seed 100, target-initialisation seed 99, correct circuit). The values of $A_0$ differ from the noiseless values of Table~\ref{tab:acc} for the same nominal Haar seed, so the unitaries used here are not those of the hardware runs and the table is not to be compared with hardware results.}
\label{tab:thr}
\begin{ruledtabular}
\begin{tabular}{cccccc}
$(d,\nt)$ & $A_0$ & $\Amix$ & Guess & $p_{\max}$ & $\tau_{\max}/T_{\mathrm{mem}}$\\
\hline
(4,1) & 0.960 & 0.488 & 0.3125 & 0.339 & 0.415\\
(7,1) & 0.986 & 0.493 & 0.0391 & 0.377 & 0.473\\
(4,2) & 0.921 & 0.266 & 0.3125 & 0.184 & 0.204\\
\end{tabular}
\end{ruledtabular}
\end{table}

For well-separated eigenphases $\Amix\approx A_0/N$ (0.480 against 0.488, and 0.4929 against 0.4929, for $\nt=1$). For $(4,2)$, $\Amix=0.266$ against $A_0/N=0.230$, because the smallest eigenphase gap (2.8 bins) is comparable to the acceptance window ($\pm2$ bins). The quantity $\Amix$ is also the acceptance of a forger who knows nothing about $U$ and hands a state of its choosing to stage 2: averaged over Haar $U$, $\langle u_k|\sigma|u_k\rangle=1/N$, so the expected acceptance is $\Amix\approx A_0/N$. For $\nt=1$ this floor is about 0.49, far above the uniform guess, so the uniform-guess line understates the false-accept rate of single-target instances. It agrees with the bound $1/(2^{\nt}-|Q_A|)=1/2$ of Ref.~\cite{Ghosh2024} for an empty query set at $\nt=1$. Results for $\nt=1$ should therefore be compared with $\Amix$ and not only with the uniform line. For $(4,2)$, $\Amix$ is below the uniform guess; the uniform guess is a different model (classically guessing $m_2$ without a token) and is neither an upper nor a lower bound on substitution. Feeding $I/N$ as the initial target state of stage 1 gives $A=0.948$, 0.987 and 0.946 for the three cases, close to $A_0$, so the consistency acceptance does not depend on the initial target state. A device-impostor model with a different unitary $U'$ in stage 2 is not analysed here.

\section{Error mitigation}
\label{sec:em}

Error correction would suppress noise but needs many extra qubits and gates, and each extra gate is itself a noise source. Error mitigation instead post-processes results from noisy circuits, at the cost of additional executions \cite{Temme2017,Li2017,Kandala2019,Cai2023}. We consider (i)~readout-error mitigation (REM) \cite{Bravyi2021}, (ii)~zero-noise extrapolation (ZNE) by global circuit folding at noise scales $\lambda=1,3,5$ with linear extrapolation \cite{Temme2017,GiurgicaTiron2020}, performed with Mitiq \cite{LaRose2022}, (iii)~dynamical decoupling \cite{Viola1999}, and (iv)~IonQ's debiasing and sharpening. Dynamical decoupling results are not reported in the present data set. The mitigation targets error categories (i) and (ii) of Sec.~\ref{sec:theory}; memory errors on the token are outside its scope.

\begin{figure*}
\includegraphics[width=0.36\textwidth]{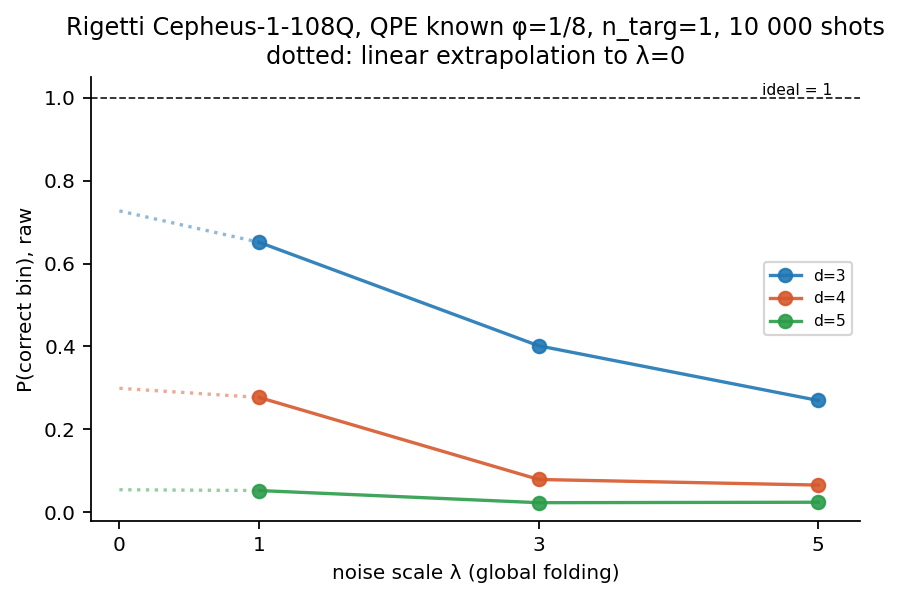}\hfill
\includegraphics[width=0.54\textwidth]{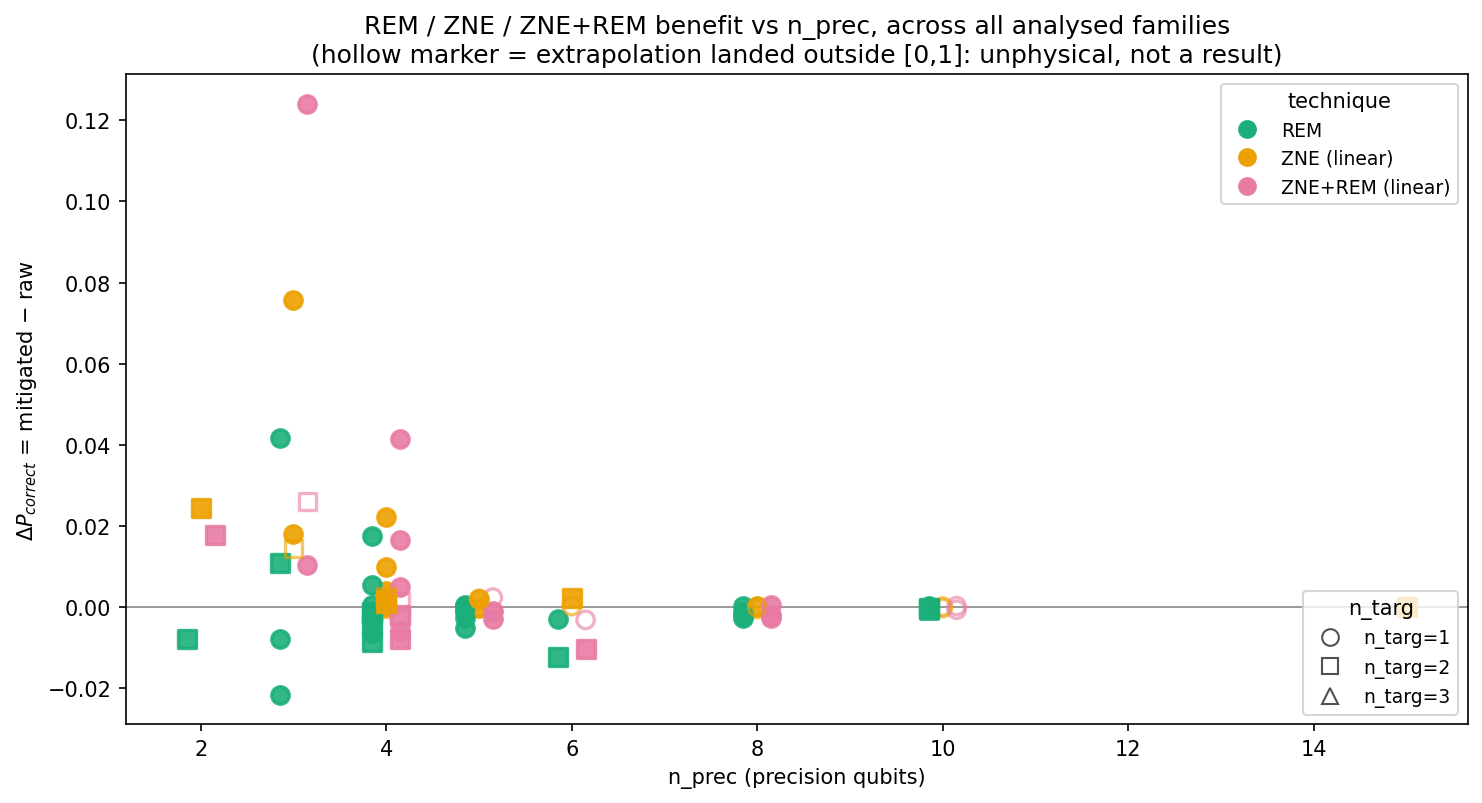}
\caption{Error mitigation on Rigetti Cepheus-1-108Q (7 August 2026). Left: single-stage QPE with known $\varphi=1/8$, $\nt=1$, $d=3,4,5$, 10\,000 shots per $\lambda$; probability of the correct bin against the noise scale $\lambda$ for global folding, with the linear extrapolation to $\lambda=0$ (dotted). Right: change of the correct-bin probability, mitigated minus raw, against $d$ for REM, linear ZNE and ZNE+REM over the 37 families; hollow markers are extrapolations outside $[0,1]$.}
\label{fig:em}
\end{figure*}

\emph{Rigetti Cepheus-1-108Q.} Thirty-seven single-stage QPE families (known $\varphi=1/8$ and Haar-random $U$ with seed 10, $\nt=1$ to 5, $d=2$ to 15) were processed with REM, linear ZNE and ZNE+REM. Figure~\ref{fig:em} (right) shows the change of the probability of the correct bin, $\Delta P_{\mathrm{correct}}=P_{\mathrm{mitigated}}-P_{\mathrm{raw}}$. The gains are at most about 0.12 and occur only at $d\le4$; at $d\ge8$ the change is approximately zero. Many ZNE and ZNE+REM extrapolations fall outside $[0,1]$ and are unphysical, so the quoted fractions of improved families must be read with that in mind: REM gives 33 of 37 physical results, 27\% improved and a mean change of $-0.0005$; ZNE gives 14 of 37 physical results, 86\% improved and a mean change of $+0.0115$; ZNE+REM gives 15 of 37 physical results, 47\% improved and a mean change of $+0.0120$. An example (Fig.~\ref{fig:em}, left) for known $\varphi=1/8$ and $\nt=1$: the probability of the correct bin at $\lambda=1/3/5$ and after extrapolation is $0.651/0.402/0.270\to0.727$ at $d=3$, $0.277/0.079/0.066\to0.299$ at $d=4$, and $0.052/0.023/0.024\to0.054$ at $d=5$, against an ideal value of 1. The extrapolation therefore recovers little where the signal is already weak.

\emph{IonQ Forte-Enterprise-1.} Debiasing was tested on the bit-order-error circuits only (Figs.~\ref{fig:debias} and \ref{fig:single}), in single-stage QPE for $d=4,6,10$ and in two-stage QPUF runs for $d=2$ ($\nt=2$) and $d=4$ ($\nt=1$), one run each. It does not improve the top-bin probability in either single-stage case, and its effect on the two-stage acceptance (0.466 against 0.442 raw for $d=4$, with a noiseless value of 0.460) is of the order of the statistical error. No ZNE, DDD or REM results exist on IonQ.

\section{Discussion}
\label{sec:disc}

\emph{What the data show.} On IonQ Forte-1 with the correct circuit, the PE-QPUF verification rate follows the noiseless prediction closely at small $d$, declines relative to it as $d$ grows, and stays above the analytic lower bound of Ref.~\cite{Ghosh2024} and above the uniform guess for $d\ge7$ (Table~\ref{tab:acc}). On Rigetti Cepheus-1-108Q the acceptance at $d=3$ and $5$ equals the uniform guess, and mitigation does not change this for $d\ge8$ and recovers only a small part of the signal at $d\le4$. The Forte-Enterprise-1 data of June 2026 show that the hardware faithfully executes the submitted circuit, but they cannot test the protocol because of the bit-order error. A cross-device comparison of PUF acceptance is therefore not available from the present data: the June Forte-Enterprise-1 runs used the bit-order-error circuit, the April Forte-1 runs are two-stage while the Rigetti mitigation data are single-stage QPE, with different parameters, and the only Forte-Enterprise-1 run of the correct circuit is a single probe. The statements that the Forte-1 runs lie below the noiseless ideal at every $d$ and that the Rigetti QPE runs lose correct-bin weight with $d$ refer to different protocols and should not be read as a ranking of the devices.

\emph{Security and implementability.} The protocol needs a measurement of the first precision register, a deep circuit with controlled powers on $d$ precision qubits, and for $\nt>1$ controlled $n$-qubit unitaries of exponential complexity. The first requirement is not tested on hardware, because the submitted programs defer all measurements to the end (Sec.~\ref{sec:impl}); the other two are limited by an effective budget of $10^2$ to $10^3$ two-qubit gates. The guessing probability $(2\Delta+1)/2^d$ is only about $5\times10^{-3}$ at $\Delta=2$ and $d=10$, and for $\nt=1$ the substitution floor $\Amix\approx0.49$ dominates. The security results of Ref.~\cite{Ghosh2024} require exponentially large dimensions, and they identify the exponential gate cost of the controlled powers as the main obstacle to a PE-QPUF. We avoid this cost only because $U$ is known classically, so our experiments test the circuit-level robustness of the protocol and not a physical QPUF. Ghosh \emph{et al.}\ point to faster phase estimation \cite{Svore2013}, which has logarithmic depth but exponential classical post-processing, and to Hamiltonian engineering of the powers of $U$ as routes to a lower cost.

\emph{Robustness window for $\Delta$.} The tolerance must exceed the hardware-induced spread of $m_2-m_1$ and stay below the value at which guessing succeeds with non-negligible probability; for a noisy device this window may be empty, as on Rigetti. Error mitigation can widen the window for the legitimate device but cannot reduce the adversary's baseline. The memory analysis of Sec.~\ref{sec:theory} adds a second constraint: for $A^*=0.8$ a depolarizing memory must keep $p<0.18$ to $0.38$ in the cases considered, which corresponds to a storage time of $0.2$ to $0.5\,T_{\mathrm{mem}}$.

\emph{PUF characteristics.} For a PUF, three characterisations quantify its performance: the Hamming weight (randomness), the Hamming distance between instances (uniqueness) and the bit error rate (robustness). The metrics of classical PUFs carry over to the quantum case, with the difference that the probabilities are obtained after a series of measurements. The acceptance rate of this work is the robustness metric. Uniqueness and randomness would require data from independently configured instances, which do not exist yet, and neither do imposter data (a different unitary or device in stage 2) or adversarial tests such as replay, approximate cloning or state-discrimination attacks.

\emph{Relation to other QPUF models.} Ref.~\cite{Ghosh2024} compares its models with the QR-PUF of {\v S}kori{\'c} \cite{Skoric2010}, whose challenge-response table is classical, whose unitary is known and whose certifier is trusted, and with the hybrid PUF of Chakraborty \emph{et al.}\ \cite{Chakraborty2023}, which relies on the secrecy of a classical PUF output. A comparison of QPUF models is also given by Galetsky \emph{et al.}\ \cite{Galetsky2022}. Pseudorandom unitaries and unitary designs can serve as QPUFs against adversaries with query access only \cite{Doosti2022}, but an adversary with physical access could learn them gate by gate \cite{Ghosh2024}; for multi-qubit secrets this is the relevant trade-off, since our Haar-random secret is exact only for $\nt=1$ and efficient designs are available for $\nt>1$ \cite{Haferkamp2022}. Man-in-the-middle and jamming attacks are outside the scope of Ref.~\cite{Ghosh2024} and of this work.

\emph{Conditions without data.} The main gaps are: IonQ hardware runs of the correct circuit at large $d$ and for multi-qubit targets, including the Forte-Enterprise-1 reservation runs whose results were not retrieved; an experiment with genuine mid-circuit measurement and a swept storage delay $\tau$, to compare a measured $T_{\mathrm{mem}}$ with the threshold of Eq.~\eqref{eq:pmax}; two-stage QPUF runs on IQM devices; repeats and further seeds of the one-target Forte-1 sweep to obtain seed-to-seed and run-to-run spread; imposter and adversarial data; ZNE, DDD and REM on IonQ; $t$-design secrets and non-product target states; and variation of the target initialisation, which was fixed by one seed in all runs.

\emph{Limitations.} The token is not stored in quantum memory between the stages. The Haar-random secret is exact only for $\nt=1$. Runs used 100 to 50\,000 shots, so the statistical uncertainty on small acceptance rates is not negligible, and device specifications and prices change frequently. Mid-circuit measurement is not tested by any submitted program, and the measurement ordering used in the hardware circuits is not validated here.

\section{Conclusion}
\label{sec:concl}

We implemented the PE-QPUF of Ghosh \emph{et al.}\ as a two-stage QPE protocol and ran it on cloud-accessible processors. We bounded the token-memory error that the acceptance can tolerate. For one target qubit and up to ten precision qubits, IonQ Forte-1 produces sharp coincidence clusters at $\pm\varphi$ and accepts the device with an acceptance of 0.81, 0.66 and 0.60 at $\Delta=2$ for $d=4,7,10$, above the analytic lower bound of 0.27. The June runs on Forte-Enterprise-1 used a circuit with a bit-order error and are not evidence for a working response; on Rigetti Cepheus-1-108Q the acceptance is at the uniform-guess value, and error mitigation gives at most about 0.12 at $d\le4$ and none at $d\ge8$. GHZ, QFT and QPE benchmarks are consistent with all-to-all connectivity and low two-qubit error being the decisive hardware features for this protocol class, and that platform limits on gates and shots restrict the usable part of the advertised qubits. Future work includes corrected IonQ runs at large $d$ and multi-qubit targets, an experiment with mid-circuit measurement and storage delay, quantum memory for the token, approximate unitary designs for multi-qubit secrets, and adversarial tests of unforgeability.

\begin{acknowledgments}
We thank Yonghoon Lee for his contribution to the data generation and the Amazon Braket technical staff for guidance on Braket Direct reservations, runtime estimation and device limits. Through the help of Michael Brett and Julian Ko, the credits for the Braket experiments were contributed by AWS and ISBC. Code, seed-logged job records and analysis notebooks will be made available in a project repository.
\end{acknowledgments}

\appendix

\section{Summary of experiments performed}
\label{app:summary}
Table~\ref{tab:summary} summarizes the experiments performed for the data collection. The trials were made between April and November 2026, and the systems were updated occasionally in the meantime.

\begin{table*}
\caption{Experiments performed, aggregated from 292 task entries. Runs are given as total (with data/failed/unretrieved). $\nt$ is the number of target qubits. GHZ and QFT rows have no $d$.}
\label{tab:summary}
\begin{ruledtabular}
\begin{tabular}{p{0.25\textwidth}p{0.34\textwidth}cp{0.16\textwidth}l}
Experiment & Device & $\nt$ & Mitigation & Runs\\
\hline
GHZ & Ankaa-3, Cepheus, Emerald, Forte-Enterprise-1, Garnet & -- & none & 12 (9/3/0)\\
QFT & Ankaa-3, Cepheus, Emerald, Garnet & -- & none & 9 (2/7/0)\\
Single-stage QPE ($T$ gate) & Cepheus, Emerald, Forte-1, Forte-Enterprise-1, Garnet, IBEX-Q1 & 1 & none & 31 (29/2/0)\\
Two-stage QPUF, $d=2$--10 & Forte-1 & 1 & none & 12 (12/0/0)\\
Two-stage QPUF, on-demand & Forte-Enterprise-1 & 1, 2 & debias / none & 4 (4/0/0)\\
Two-stage QPUF, reservation & Forte-Enterprise-1 & 1--3 & none & 10 (5/0/5)\\
Single-stage QPE, Haar $U$ & Forte-Enterprise-1 & 1, 2 & debias / none & 9 (9/0/0)\\
Single-stage QPE & Rigetti Cepheus & 1--5 & REM, REM+ZNE, none & 101 (101/0/0)\\
REM calibration circuits & Rigetti Cepheus & 1--3 & REM, REM+ZNE & 82 (82/0/0)\\
Two-stage QPUF & Rigetti Cepheus & 1, 2 & ZNE+REM, none & 13 (13/0/0)\\
Two-stage QPUF, on-grid unitary & simulator / not submitted & 3 & none, REM, noise sweep & 9 (no hardware data)\\
\end{tabular}
\end{ruledtabular}
\end{table*}

\section{Braket Direct guidance}
\label{app:braket}

AWS technical staff gave the following guidance for the reservation. The runtime on IonQ can be estimated from the per-gate, per-shot numbers on the console, plus 30 seconds of overhead per task. A maximum of 5000 shots per task applies on IonQ devices because of the long execution times, which risk the execution not finishing within the reservation window; this was undocumented at the time. The circuit fidelity should be checked: with a two-qubit infidelity of 0.75\% (the median fidelity of about 99.6\% listed for Forte-Enterprise-1 corresponds to a lower infidelity) a few hundred two-qubit gates already make the output effectively noise, and 20\,000 gates are expected to be too noisy. The circuit should be run on a device emulator, and a smaller version on the device, before spending significant money. Tasks should be submitted before the reservation starts, and they begin executing as soon as it starts.

\bibliography{refs}

\end{document}